\documentclass[letterpaper]{article} 
\usepackage{aaai2027}  
\usepackage[hyphens]{url}  
\usepackage{graphicx} 
\usepackage{natbib}  
\usepackage{caption} 
\usepackage{algorithm}
\usepackage{algorithmic}

\usepackage{amsmath}
\usepackage{amsfonts}

\usepackage{subfigure}
\usepackage{subcaption}

\usepackage{newfloat}
\usepackage{listings}
\DeclareCaptionStyle{ruled}{labelfont=normalfont,labelsep=colon,strut=off} 
\floatstyle{ruled}
\newfloat{listing}{tb}{lst}{}
\floatname{listing}{Listing}

\usepackage{booktabs}
\usepackage{multirow}
\nocopyright 

\title{EpiGate: Epistemic Signal Gating via Mutual Cross-Reasoning Graphs for Noisy Embodied Audio-Visual Question Answering}
\author{
    Xiangyu Kong\equalcontrib\corresponding,
    Yajing Zhou\equalcontrib\thanks{Work performed while interning at BIGAI.}\\
}
\affiliations{

    College of Computer Science, Beijing Information Science and Technology University\\
    Changping, Beijing, 102206, China\\
    xykong@bistu.edu.cn
}

\begin{document}

\maketitle

\begin{abstract}
Embodied Audio-Visual Question Answering (AVQA) requires agentic systems to integrate spatial audio and visual perception for target localization. While state-of-the-art reasoning pipeline like SAVVY\cite{chen2026savvy} enables multimodal large language models (MLLMs) achieve high accuracy under pristine conditions, real-world environmental noise and sensory interference cause severe performance drops—with directional localization accuracy greatly. To achieve robust spatial reasoning against such interference, we draw inspiration from human sensory processing\cite{kording2007causal,macaluso2005multisensory,tolman1948cognitive}: humans resolve environmental ambiguity by cross-referencing uncertain cues against a coarse internal mental map and performing epistemic verification to filter out corrupted inputs. Translating this cognitive scheme into a computational framework, we present EpiGate, an embodied reasoning framework powered by Mutual Cross-Reasoning (MCR) Graphs. EpiGate first constructs a rough spatial topology graph to anchor multimodal observations, then executes a reciprocal verification loop ($A \rightleftharpoons B$) between visual observations and acoustic cues to perform epistemic signal gating. This mutual reasoning mechanism dynamically evaluates signal reliability, resolves cross-modal conflicts, and acts as an explicit decision frontier to separate in-view from out-of-view targets. Extensive experiments demonstrate that EpiGate effectively restores spatial reasoning capabilities under severe noise, boosting directional accuracy via nearly recovering performance level on clean data.
\end{abstract}


\section{Introduction}
\label{sec:intro}

\begin{figure*}[t]
    \centering
    \includegraphics[width=.95\textwidth]{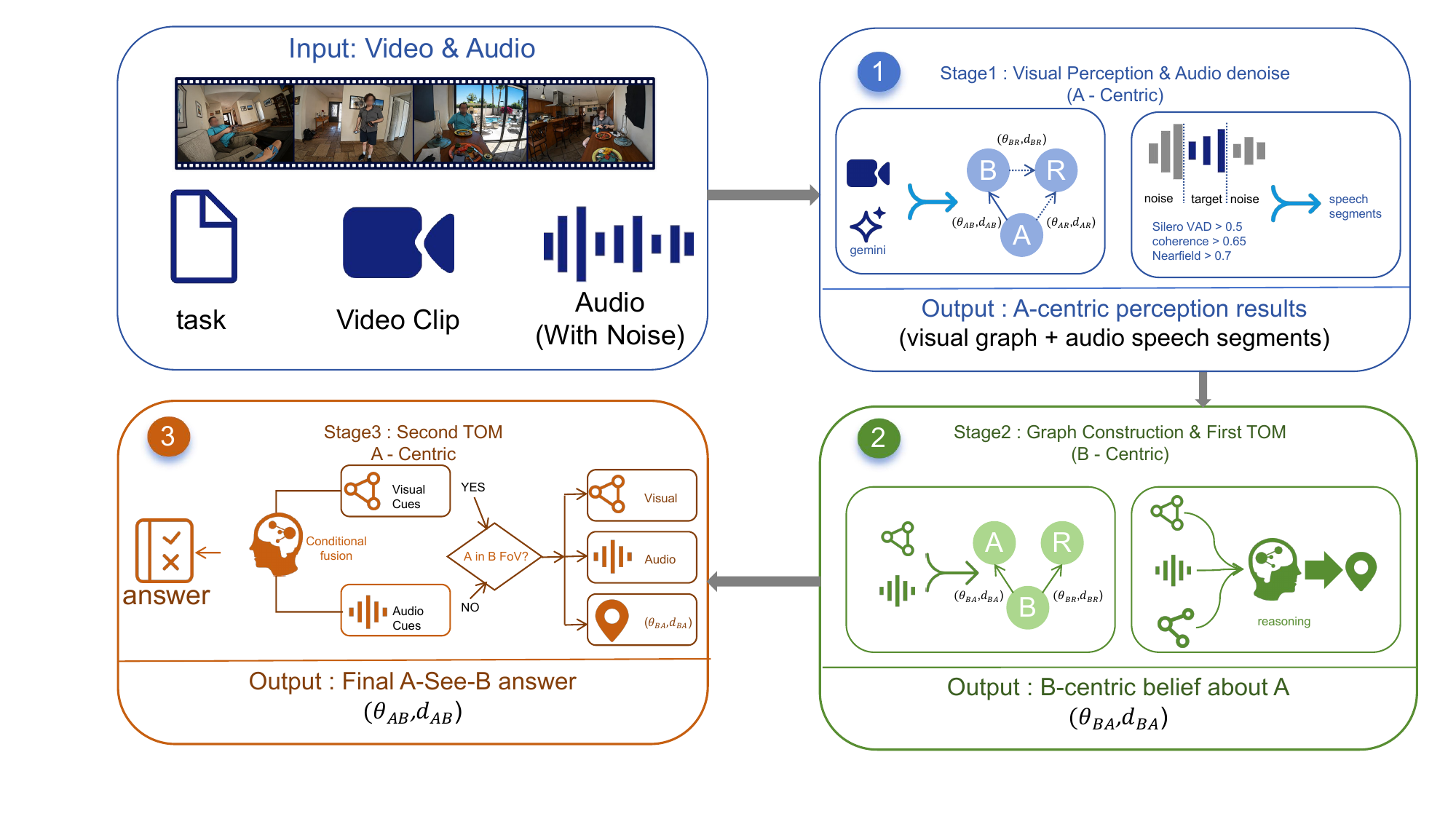}
    \caption{\textbf{Overview of the \textsc{EpiGate} Framework.} \textbf{Stage 1 ($A$-Centric):} Extracts egocentric visual topology graphs (linking Agent $A$, Target $B$, and Reference $R$) and performs acoustic filtering. \textbf{Stage 2 ($B$-Centric First ToM):} Reconstructs $B$'s spatial belief about $A$, predicting target-to-agent coordinates $(\theta_{BA}, d_{BA})$. \textbf{Stage 3 ($A$-Centric Second ToM \& Epistemic Gating):} Evaluates $A$'s visibility in $B$'s Field of View ($\mathrm{FoV}_B$) to dynamically gate visual and acoustic clues for final conditional fusion and spatial answer generation $(\theta_{AB}, d_{AB})$.}
    \label{fig:main_pipeline}
\end{figure*}

Embodied AI agents operating in complex physical environments must seamlessly integrate multimodal signals to navigate, interact, and perform spatial reasoning \cite{das2018embodied, chen2020soundspaces, liu2026jaeger}. Recent advances in Multimodal Large Language Models (MLLMs) and Audio-Visual Question Answering (AVQA) \cite{yun2021pano, li2022learning, yang2022avqa, wu2025avqacl}—such as SAVVY \cite{chen2026savvy}—have made impressive strides in spatial audio-visual localization. However, although frameworks like SAVVY utilize real-world egocentric recordings from datasets like Aria Everyday Activities (AEA) \cite{lv2024aria}, their benchmark construction deliberately selects curated, uncorrupted video frames and clean audio clips. Consequently, these models operate under idealized conditions, leaving their resilience to real-world sensory degradation largely untested.

In everyday physical environments, perceptual streams are continuously corrupted by diverse forms of sensory interference, ranging from \textit{Egocentric Self-Noise} (ESN, e.g., footsteps, motor hums) and \textit{Off-Camera Ambient Speech} (OAS) to transient \textit{Event-Adjacent Acoustic Distractors} (EAD, e.g., door slams) \cite{ma2021smil, shi2025towards}. When deployed under such natural conditions, state-of-the-art MLLMs suffer severe performance collapses; for instance, directional localization accuracy plunges from $84.7\%$ to $69.4\%$, with out-of-view target prediction degrading to a meager $39.1\%$. Standard end-to-end multimodal architectures typically rely on continuous line-of-sight visual cues or uncorrupted acoustic channels \cite{nagrani2021attention}. When faced with sudden target occlusions or ungrounded interference, these black-box fusion approaches lack explicit verification mechanisms, frequently resulting in severe spatial hallucinations.

In stark contrast, human perception exhibits extraordinary resilience under severe sensory ambiguity. Rather than relying on rigid feedforward associations, humans cross-reference uncertain cues against internal cognitive maps \cite{tolman1948cognitive, macaluso2005multisensory} and perform causal Bayesian inference to resolve whether disparate sensory cues share a common spatial origin \cite{kording2007causal}. This structural anchor enables humans to execute dynamic \textbf{epistemic verification}—evaluating whether an incoming acoustic signal logically originates from a candidate object's spatial position or is merely deceptive background noise. 

Crucially, the key to this human capability lies in a \textbf{mutual cross-reasoning strategy} rooted in perspective projection and Theory of Mind principles \cite{rabinowitz2018machine}. Rather than evaluating spatial relations unidirectionally, cognitive processing performs reciprocal verification ($A \rightleftharpoons B$): validating the candidate target from the agent’s egocentric perspective ($A \rightarrow B$) while simultaneously projecting into the target's local reference frame ($B \rightarrow A$). This bidirectional spatial perspective-shifting acts as a powerful epistemic filter. If a localized acoustic cue conflicts with the target’s inferred perceptual frustum, spatial orientation, or topological neighborhood, it is confidently gated out as ambient interference or self-noise.

To operationalize this cognitive insight, we present \textsc{EpiGate}, a novel framework designed for noise-resilient embodied audio-visual spatial reasoning. At the core of \textsc{EpiGate} is a \textbf{Mutual Cross-Reasoning (MCR) Engine} operating on an egocentric spatial topology graph. By establishing a reciprocal verification loop between visual topology and candidate spatial cues, \textsc{EpiGate} performs epistemic signal gating—evaluating signal reliability, resolving cross-modal conflicts, and establishing an explicit decision boundary to separate in-view from out-of-view targets. Extensive empirical evaluations validate the effectiveness of this architecture: \textsc{EpiGate} effectively restores overall directional accuracy under heavy noise from $69.4\%$ back to $82.6\%$ (improving out-of-view target accuracy from $34.21\%$ to $48.68\%$), with detailed noise breakdown revealing that reciprocal gating corrects over $81\%$ of errors caused by off-camera ambient speech, while qualitative case studies illustrate how the framework prevents false associations with in-view distractors like active televisions and pinpoints remaining boundaries in extreme multi-path reverberation.

Our main contributions are summarized as follows:
\begin{enumerate}
    \item \textbf{Interference-Augmented AVQA Benchmark:} Exposing the limitation of existing benchmarks that filter for clean segments, we construct a realistic, interference-augmented benchmark built upon AEA \cite{lv2024aria} and SAVVY-Bench annotations \cite{chen2026savvy}. Using speaker-aware adaptive context expansion, we restore natural event-adjacent speech and environmental noise without semantic contamination.
    
    \item \textbf{Mutual Cross-Reasoning Framework:} We propose \textsc{EpiGate}, a structured framework that couples spatial topology graph construction with reciprocal ($A \rightleftharpoons B$) epistemic verification to dynamically gate conflicting visual and acoustic clues.
    
    \item \textbf{Comprehensive Empirical Analysis:} Through extensive quantitative benchmarks, systematic ablations, noise category breakdowns, and case studies (including failure modes under extreme reverberation), we demonstrate that \textsc{EpiGate} effectively resolves spatial ambiguity and out-of-view localization under severe noise.
\end{enumerate}

\section{Related Work}
\label{sec:related_work}

\subsection{3D Spatial Reasoning in MLLMs}
Spatial reasoning is foundational for embodied AI agents operating in complex physical environments \cite{das2018embodied}. Traditional spatial grounding approaches heavily relied on pre-segmented 3D bounding boxes or discrete topological nodes \cite{chen2020soundspaces}. With the emergence of Multimodal Large Language Models (MLLMs), recent work has increasingly focused on zero-shot spatial localization and relational reasoning directly from visual and auditory inputs \cite{nagrani2021attention, deshmukh2024domain}. However, standard MLLMs typically process multimodal inputs via feedforward projection layers, lacking explicit spatial frame-of-reference transformations \cite{tolman1948cognitive, macaluso2005multisensory}. As a result, when visual targets become occluded or out-of-view, purely visual or naive MLLMs struggle with coordinate shifts and perspective projections, frequently suffering from spatial hallucinations and degraded directional grounding \cite{rabinowitz2018machine}.

\subsection{Audio-Visual Grounding and Spatial QA}
Integrating acoustic signals with visual scenes provides critical spatial priors, particularly for non-line-of-sight and out-of-view targets \cite{senocak2018learning, tian2018audio, majumder2021move2hear}. Early Audio-Visual Question Answering (AVQA) benchmarks focused on 2D video datasets or clean synthetic environments \cite{yun2021pano, li2022learning, yang2022avqa}. Recently, \textsc{SAVVY} \cite{chen2026savvy} advanced spatial audio-visual reasoning by introducing 3D spatial awareness using real-world egocentric recordings from the Aria Everyday Activities dataset \cite{lv2024aria}. Meanwhile, benchmarks like \textsc{JAEGER} \cite{liu2026jaeger} introduced joint 3D audio-visual grounding and physical environment reasoning. Despite these advancements, existing AVQA frameworks operate under an idealized assumption: the acoustic stream is assumed to be uncorrupted, or the visual scene provides uninterrupted guidance. When applied to real-world deployment, these frameworks fail to account for complex multi-source acoustic interactions and ungrounded distractors.

\subsection{Attempts towards Sensory Noise}
Real-world environments are inherently noisy, characterized by Egocentric Self-Noise (ESN), Off-Camera Ambient Speech (OAS), and Event-Adjacent Acoustic Distractors (EAD) \cite{ma2021smil}. To address multi-source sound environments, recent navigation frameworks such as BeDAViN \cite{shi2025towards} have introduced realistic noisy sound datasets for embodied agents. However, while works like BeDAViN primarily focus on low-level motor navigation and sound source separation \cite{defossez2020real, ravanelli2021speechbrain}, they do not tackle high-level cognitive spatial reasoning or epistemic verification. Current SOTA MLLM-based architectures like \textsc{SAVVY} \cite{chen2026savvy} lack explicit mechanisms to resolve causal cross-modal conflicts \cite{kording2007causal}. When extraneous acoustic signals (e.g., ambient chatter or background TVs) override visual cues, these models mistakenly ground misleading audio signals, leading to severe accuracy degradation. \textsc{EpiGate} directly bridges this gap by introducing a reciprocal Mutual Cross-Reasoning ($A \rightleftharpoons B$) engine that establishes formal epistemic verification over spatial topology graph representations under heavy sensory noise.

\section{Problem Formulation \& Benchmark Extension}
\label{sec:problem_formulation}
Formally, given a noisy audio-visual sequence $(V, A)$ and a spatial query $Q$, the objective is to estimate the target object's egocentric relative orientation and distance $(\theta_{AB}, d_{AB})$ by disentangling genuine spatial cues from deceptive environmental interference. Existing embodied Audio-Visual Question Answering (AVQA) benchmarks, such as SAVVY-Bench \cite{chen2026savvy}, rely on heavily curated and clipped video segments where acoustic signals are artificially isolated. Our extension is constructed only from the ego-distance subset of SAVVY-Bench; exocentric and exo-direction samples are not included. Therefore, the reduction from 1,522 original clips to 631 extended clips reflects task-subset selection rather than sample removal during context expansion. To evaluate models under realistic sensory conditions, we introduce the \textsc{EpiGate} Extended Evaluation Set by performing context front/rear expansion of 2s on SAVVY-Bench as detailed in Table~\ref{tab:dataset_statistics}. This expansion deliberately restores natural event-adjacent ambient speech, egocentric self-noise, and off-camera acoustic distractors without introducing semantic contamination.

\begin{table}[t]
\centering
\caption{Comparison between the original SAVVY-Bench and our speaker-aware context-extended evaluation set.}
\label{tab:dataset_statistics}
\begin{tabular}{l c c c}
\toprule
Dataset & \# Clips & Avg. Duration & Total \\
\midrule
SAVVY-Bench & 1,522 & 2.22 s & 3,371.14 s \\
SAVVY-Extended & 631 & 5.58 s & 3,520.26 s \\
\bottomrule
\end{tabular}
\end{table}

\section{Method - Epistemic Signal Gating via Reciprocal Verification}
\label{sec:methodology}

Standard embodied Audio-Visual Question Answering (AVQA) frameworks rely on the assumption of clean, uncorrupted sensory channels. Under ideal conditions, models directly map raw visual frames $V$ and acoustic signals $A$ to an answer space $\mathcal{Y}$ via end-to-end multimodal fusion: $y^* = \arg\max_{y \in \mathcal{Y}} P(y \mid V, A, Q)$, where $Q$ represents the textual query. However, in real-world deployment, perceptual streams are corrupted by severe environmental interference—including visual occlusions, acoustic reflections, egocentric self-noise, and off-camera distractions. Unconstrained models suffer from spatial hallucinations because they lack a physical reality check to evaluate signal credibility. In contrast, human perception achieves resilience by cross-verifying incoming cues against an internal spatial map. Inspired by this cognitive mechanism, \textsc{EpiGate} replaces black-box fusion with a Mutual Cross-Reasoning (MCR) framework. By executing a reciprocal Theory of Mind (ToM) perspective projection ($A \rightleftharpoons B$), \textsc{EpiGate} dynamically gates corrupted signals to perform noise-resilient spatial localization.

\noindent{\bf Mutual Cross-Reasoning (MCR) Pipeline} As illustrated in Figure~\ref{fig:main_pipeline}, \textsc{EpiGate} processes raw multimodal inputs through a three-stage pipeline that alternates between agent-centric ($A$-centric) and target-centric ($B$-centric) perspectives:

\paragraph{Stage 1: Egocentric Perception ($A$-Centric)}
In the initial $A$-centric stage, the agent extracts basic spatial topology and filters raw acoustic signals:
\begin{itemize}
    \item \textbf{Visual Topology Graph ($A \rightarrow B, R$):} Given visual frames $V$, an MLLM constructs a coarse spatial topology graph anchored by Agent $A$, target candidate $B$, and environmental reference objects $R$. The graph encodes relative direction $\theta$ and distance $d$ vectors, denoted as $(\theta_{AB}, d_{AB})$ and $(\theta_{AR}, d_{AR})$.
    \item \textbf{Acoustic Filtering:} To isolate genuine sound source candidates from background noise, raw multi-channel audio tracks $A$ undergo signal validation. Speech segments are retained if they pass voice activity and spatial coherence thresholds ($\text{VAD} > 0.5, \text{coherence} > 0.65$), yielding clean candidate audio clips.
\end{itemize}
In addition, Gemini provides a model-estimated reliability score for each visual and acoustic clue, which is used as auxiliary evidence during the subsequent gating process.
\paragraph{Stage 2: Graph Reconstruction \& First ToM Perspective Projection ($B$-Centric)}
To verify whether candidate spatial cues are physically plausible, \textsc{EpiGate} projects into the local reference frame of target $B$:
\begin{equation}
    \mathcal{G}_B = \mathrm{Proj}_{A \to B}(\mathcal{G}_A, \mathbf{F}_A),
\end{equation}
where $\mathcal{G}_A$ is the $A$-centric visual graph and $\mathbf{F}_A$ is the candidate acoustic feature. 

In this $B$-centric coordinate space, the engine computes $B$'s belief about Agent $A$, inferring the reciprocal direction and distance vectors $(\theta_{BA}, d_{BA})$ alongside relative landmark vectors $(\theta_{BR}, d_{BR})$. This perspective transformation yields a target-centric spatial belief representation that acts as a structural anchor for cross-modal verification.Importantly, this $B$-centric representation is inferred entirely from Agent $A$'s observations; no real visual stream from Agent $B$ is provided at inference time.

\paragraph{Stage 3: Second ToM Epistemic Signal Gating \& Conditional Fusion ($A$-Centric)}
The final stage transforms back to the $A$-centric frame to perform epistemic signal gating. 
Here, two complementary visibility relations are considered. 
The first evaluates whether target $B$ is directly visible to Agent $A$, i.e., 
$B \in \mathrm{FoV}_A$, which determines the availability of direct visual evidence. 
The second evaluates whether Agent $A$ falls within Target $B$'s inferred Field of View, 
i.e., $A \in \widehat{\mathrm{FoV}}_B$, which is used to verify whether an acoustic cue is spatially consistent with $B$.

The reciprocal visibility condition is defined as:
\begin{equation}
    \mathbb{I}_{\text{In-FoV}_B} = \begin{cases}
        1, & \text{if } A \in \widehat{\mathrm{FoV}}_B, \\
        0, & \text{otherwise}.
    \end{cases}
\end{equation}

When $B \in \mathrm{FoV}_A$, the current visual observation provides direct spatial evidence and is combined with the available acoustic clue. 
When $B \notin \mathrm{FoV}_A$, \textsc{EpiGate} further checks the inferred orientation of $B$ and the reciprocal visibility condition $\mathbb{I}_{\text{In-FoV}_B}$. 
If $B$ was previously oriented toward $A$, $\mathbb{I}_{\text{In-FoV}_B}=1$, and a speech segment is detected, the acoustic cue is considered more likely to originate from $B$. 
Its estimated direction is additionally compared with $B$'s previous spatial position to avoid accepting inconsistent acoustic observations.

In contrast, when $\mathbb{I}_{\text{In-FoV}_B}=0$, the detected speech is unlikely to originate from $B$. 
A very short estimated acoustic distance suggests possible self-speech from Agent $A$; otherwise, the signal is treated as environmental noise or an unreliable acoustic clue. 
When the acoustic localization is also inconsistent with $B$'s previous position, the framework assigns greater importance to the visual topology graph.

In addition, the reliability scores estimated in Stage~1 are used as auxiliary evidence during this process. 
Rather than relying on a single cue, \textsc{EpiGate} combines the visibility relation, acoustic-source consistency, temporal spatial consistency, and model-estimated reliability through clue-based voting before the final fusion.

Based on these gated clues, \textsc{EpiGate} dynamically adjusts the contribution of visual and acoustic evidence:
\begin{equation}
    \mathbf{H}_{\text{fused}}
    =
    \mathrm{Fusion}
    \left(
        \mathbf{F}_V,
        \mathbf{F}_A,
        (\theta_{BA}, d_{BA}),
        r_V,
        r_A
    \right),
\end{equation}
where $r_V$ and $r_A$ denote the model-estimated reliability scores of the visual and acoustic clues, respectively.

By filtering out ungrounded acoustic distractors that fail the $B$-centric perspective check, the gated multimodal representation $\mathbf{H}_{\text{fused}}$ is passed to the decoder to produce the final predicted target orientation and distance $(\theta_{AB}, d_{AB})$.

\paragraph{Implementation Details \& Model Backends.} 
Following the setup of SAVVY \cite{chen2026savvy}, Stage~1 visual graph construction and egocentric feature extraction are driven by \texttt{Gemini-2.5-Pro}. Stage~2 spatial graph reconstruction and $B$-centric perspective reasoning are powered by \texttt{DeepSeek-V4} for Theory of Mind (ToM) chain-of-thought deduction. Complete prompt templates, few-shot examples, and fine-grained graph data structure implementations are provided in the Technical Supplement.

\section{Experiments}

\subsection{Experimental Setup}

\subsubsection{Dataset and Tasks}

Our evaluation benchmark extends the Aria Everyday Activities (AEA) dataset \cite{lv2024aria} and SAVVY-Bench annotations \cite{chen2026savvy} as mentioned in \ref{sec:problem_formulation}. Using our speaker-aware context-expansion procedure with SpeechBrain embeddings \cite{ravanelli2021speechbrain}, we restore event-adjacent ambient speech, egocentric self-noise, and transient occlusions. Following SAVVY \cite{chen2026savvy}, we evaluate models on two core spatial tasks: (1) \textbf{Ego Direction Prediction}, estimating target $B$'s relative heading relative to Agent $A$'s frame, and (2) \textbf{Distance Estimation}, predicting $3\mathrm{D}$ spatial proximity between agents. Intermediate visual perception, acoustic localization, and ToM reasoning stages are also benchmarked to analyze component-wise contributions.


\subsubsection{Baselines}

We compare \textsc{EpiGate} with the following baselines and intermediate variants:

\begin{itemize}
    \item \textbf{SAVVY}: The training-free spatial-reasoning pipeline introduced with SAVVY-Bench \cite{chen2026savvy}. We evaluate it on the same interference-augmented direction and distance samples used for \textsc{EpiGate}.

    \item \textbf{Gemini-Video Direct}: A direct end-to-end baseline in which the complete video and full task instruction are provided to Gemini to generate the final direction answer without explicit staged spatial reasoning.

    \item \textbf{Stage-1 Video}: The visual perception component of our pipeline, in which Gemini extracts the relative spatial information of Agent B from Agent A's video.

    \item \textbf{Stage-1 Audio}: The audio localization component, which estimates spatial information using the audio stream.

    \item \textbf{Stage-2 B$\rightarrow$A ToM}: The first Theory-of-Mind reasoning stage, which estimates the direction of Agent A from Agent B's perspective.

    \item \textbf{Stage-3 ToM}: The second Theory-of-Mind reasoning stage, which integrates the available clues to recover the final A$\rightarrow$B ego direction.
\end{itemize}

\subsection{Main Results}

\subsubsection{Ego Direction Prediction}

Table~\ref{tab:direction_results} compares \textsc{EpiGate} with the principal baselines on the noisy ego direction prediction task. \textsc{EpiGate} achieves an ego-direction accuracy of 82.60\%, outperforming SAVVY by 13.20 percentage points on the same interference-augmented evaluation samples. This improvement indicates that the proposed dual-order reasoning pipeline is more robust than the SAVVY baseline when event-adjacent acoustic interference and incomplete visual observations are present. The direct Gemini-Video baseline achieves 79.07\%, showing that a general-purpose multimodal model can infer many spatial relationships directly from the video. However, \textsc{EpiGate} improves upon this baseline by 3.53 percentage points. The result suggests that explicitly decomposing the task into perception, reverse-perspective reasoning, and final ego-centric inference provides additional benefits beyond direct end-to-end prompting. Stage-1 Video obtains 79.74\% accuracy, which is 2.86 percentage points below the complete framework. This difference shows that the final performance gain cannot be attributed solely to visual perception. Instead, the additional audio, auxiliary-object, and B$\rightarrow$A perspective clues improve the robustness of the final spatial decision.

\paragraph{Inference Latency} 
We analyze the per-stage inference runtime. In Stage~1, raw feature extraction and baseline visual graph construction via Gemini-2.5-Pro require $59.49$\,s. In contrast, our core contribution—Stage~2 graph reconstruction and $B$-centric Theory of Mind (ToM) reasoning via DeepSeek—takes only $0.92$\,s, alongside a negligible graph processing time of $0.0004$\,s for Stage~3 epistemic gating. Thus, the added reasoning pipeline contributes less than **$1.5\%$** to the total end-to-end inference latency ($0.92$\,s vs. $59.49$\,s), confirming accuracy gains without compromising inference efficiency.

\begin{table}[t]
\centering
\caption{Predict direction on original and extended scenarios.}
\label{tab:direction_results}
\begin{tabular}{l c c}
\toprule
Method & SAVVY (\%) & Extended (\%) \\
\midrule
SAVVY & 84.7 & 69.40 \\
Gemini-Video Direct & n/a & 79.07 \\
Stage-1 Video & n/a & 79.74 \\
\textsc{EpiGate} & n/a & \textbf{82.60} \\
\bottomrule
\end{tabular}
\end{table}






\subsection{Stage-Wise Reasoning Analysis}

\begin{table}[t]
\centering
\caption{Performance of individual perception and reasoning stages.}
\label{tab:stage_results}
\begin{tabular}{l c}
\toprule
Stage or Component & Accuracy (\%) \\
\midrule
Stage-1 Video Perception & 79.74 \\
Stage-1 Audio Localization & 62.78 \\
Stage-2 B$\rightarrow$A ToM Reasoning & 61.45 \\
Stage-3 ToM with Prompt Guidance & 79.74 \\
Stage-3 ToM without Prompt Guidance & 46.26 \\
\midrule
Full Ego Direction Pipeline & \textbf{82.60} \\
\bottomrule
\end{tabular}
\end{table}

To analyze the behavior of the multi-stage pipeline, we evaluate the outputs of individual perception and reasoning stages. Results are summarized in Table~\ref{tab:stage_results}. The Stage-1 video module reaches 79.74\% accuracy, confirming that visual observations provide the most reliable individual perceptual source in the current benchmark. The audio-only module obtains 62.78\%, which is lower than the visual result because audio localization is affected by acoustic noise, self-generated sounds, reflections, and directional ambiguity. Nevertheless, audio remains valuable when Agent B is outside Agent A's visual field.

The Stage-2 B$\rightarrow$A ToM module achieves 61.45\%. This intermediate result should not be interpreted as the final direction performance because Stage 2 predicts the reverse spatial relationship from Agent B's coordinate frame. Its output functions as an additional perspective constraint for the subsequent A$\rightarrow$B inference. 
At Stage 3, explicit ToM prompt guidance produces an accuracy of 79.74\%, whereas removing the structured prompt reduces accuracy to 46.26\%. The absolute decrease of 33.48 percentage points demonstrates that the model does not reliably perform coordinate-frame conversion without explicit reasoning instructions. Structured prompting is therefore a critical component for eliciting the intended perspective-taking behavior. The complete pipeline achieves 82.60\%, exceeding every individual perception or reasoning stage. This result supports the central hypothesis that combining complementary clues is more reliable than depending on a single modality or a single reasoning direction.

\subsection{Ablation Study}

\begin{table}[t]
\centering
\caption{Ablation study of auxiliary objects on ego direction prediction.}
\label{tab:ablation_results}
\begin{tabular}{l c}
\toprule
Model Variant & Accuracy (\%) \\
\midrule
\textsc{EpiGate} without Auxiliary Objects & 81.28 \\
Full \textsc{EpiGate} & \textbf{82.60} \\
\bottomrule
\end{tabular}
\end{table}

We conduct an ablation experiment to measure the contribution of auxiliary objects used as spatial reference landmarks. Removing auxiliary objects decreases ego direction accuracy from 82.60\% to 81.28\%, corresponding to a reduction of 1.32 percentage points. This result shows that auxiliary objects provide useful reference anchors for relating the positions and orientations of Agents A and B. The relatively moderate performance decrease also indicates that the framework does not depend exclusively on auxiliary landmarks. Visual observations, audio localization, and B$\rightarrow$A perspective reasoning remain sufficient to solve a large proportion of the samples. Auxiliary objects primarily improve cases in which direct person-to-person spatial evidence is incomplete or ambiguous.

\subsection{Visibility-Based Ego Direction Analysis}

\begin{table}[t]
\centering
\caption{Ego-direction performance under different visibility conditions. ``Front'' denotes targets inside the egocentric visual field, ``Back'' denotes targets outside the visual field.}
\label{tab:visibility_results}
\begin{tabular}{l c c c}
\toprule
Method & Front & Back & Overall \\
\midrule
Stage-1 Video
& 336/378 & 26/76 & 362/454 \\
& 88.89\% & 34.21\% & 79.74\% \\
\midrule
Full \textsc{EpiGate}
& 338/378 & 37/76 & 375/454 \\
& \textbf{89.42\%} & \textbf{48.68\%} & \textbf{82.60\%} \\
\bottomrule
\end{tabular}
\end{table}

Note that this front/back partition is defined by whether $B\in\mathrm{FoV}_A$, which measures the availability of direct visual evidence and is distinct from the inferred reciprocal condition $A\in\widehat{\mathrm{FoV}}_B$ used for acoustic consistency verification.

To examine the effect of target visibility, we divide the ego direction samples into \textit{front-view} and \textit{back-view} subsets. The front-view subset contains cases in which Agent B appears inside Agent A's current visual field, while the back-view subset contains cases in which Agent B is outside the visible field. We compare the Stage-1 visual prediction with the complete \textsc{EpiGate} reasoning pipeline. As shown in Table~\ref{tab:visibility_results}, Stage-1 visual perception already performs strongly when Agent B is inside Agent A's visual field, achieving 88.89\% accuracy. The complete \textsc{EpiGate} pipeline further improves the front-view accuracy to 89.42\%, corresponding to a moderate gain of 0.53 percentage points. The improvement is substantially larger for targets outside the visual field. On the back-view subset, Stage-1 achieves only 34.21\% accuracy, whereas the complete framework reaches 48.68\%, yielding an absolute improvement of 14.47 percentage points. This result demonstrates that the main benefit of the proposed multi-stage reasoning framework arises when direct visual evidence is unavailable. In these cases, audio observations, auxiliary spatial references, and B$\rightarrow$A perspective reasoning provide complementary information for recovering the final ego direction. Despite this improvement, the performance on back-view samples remains considerably lower than that on front-view samples. This gap indicates that reasoning about out-of-view targets remains a major challenge, particularly when audio signals are noisy or when the available spatial references are incomplete.

\subsubsection{Results across Difficulty Levels}

We further report the visibility-based results separately for hard and simple samples. The detailed comparison is presented in Table~\ref{tab:difficulty_visibility_results}.

\begin{table*}[t]
\centering
\caption{Comparison between Stage-1 visual perception and the complete \textsc{EpiGate} pipeline across difficulty and visibility levels.}
\label{tab:difficulty_visibility_results}
\begin{tabular}{l l c c c}
\toprule
Difficulty & Method & Front Accuracy (\%) & Back Accuracy (\%) & Overall Accuracy (\%) \\
\midrule
\multirow{2}{*}{Hard}
& Stage-1 Video
& 89.60
& 27.66
& 76.36 \\
& Full \textsc{EpiGate}
& 88.44
& 51.06
& 80.45 \\
\midrule
\multirow{2}{*}{Simple}
& Stage-1 Video
& 88.29
& 44.83
& 82.91 \\
& Full \textsc{EpiGate}
& 90.24
& 44.83
& 84.62 \\
\midrule
\multirow{2}{*}{All}
& Stage-1 Video
& 88.89
& 34.21
& 79.74 \\
& Full \textsc{EpiGate}
& 89.42
& 48.68
& 82.60 \\
\bottomrule
\end{tabular}
\end{table*}

The difficulty-stratified results provide further insight into where the proposed reasoning pipeline is most effective. On hard samples, the complete framework improves the overall accuracy from 76.36\% to 80.45\%. This gain is primarily driven by the back-view subset, where accuracy increases from 27.66\% to 51.06\%, an absolute improvement of 23.40 percentage points. Although the front-view accuracy on hard samples decreases slightly from 89.60\% to 88.44\%, the substantial improvement on out-of-view targets results in a clear overall gain. On simple samples, the full framework improves the overall accuracy from 82.91\% to 84.62\%. The front-view accuracy increases from 88.29\% to 90.24\%, while the back-view accuracy remains unchanged at 44.83\%. These results suggest that the main advantage of cross-modal and perspective-based reasoning is concentrated in difficult out-of-view cases, where visual perception alone is insufficient.

\subsection{Evidence Source Analysis}

\begin{figure}[t]
\centering
\includegraphics[width=\linewidth]{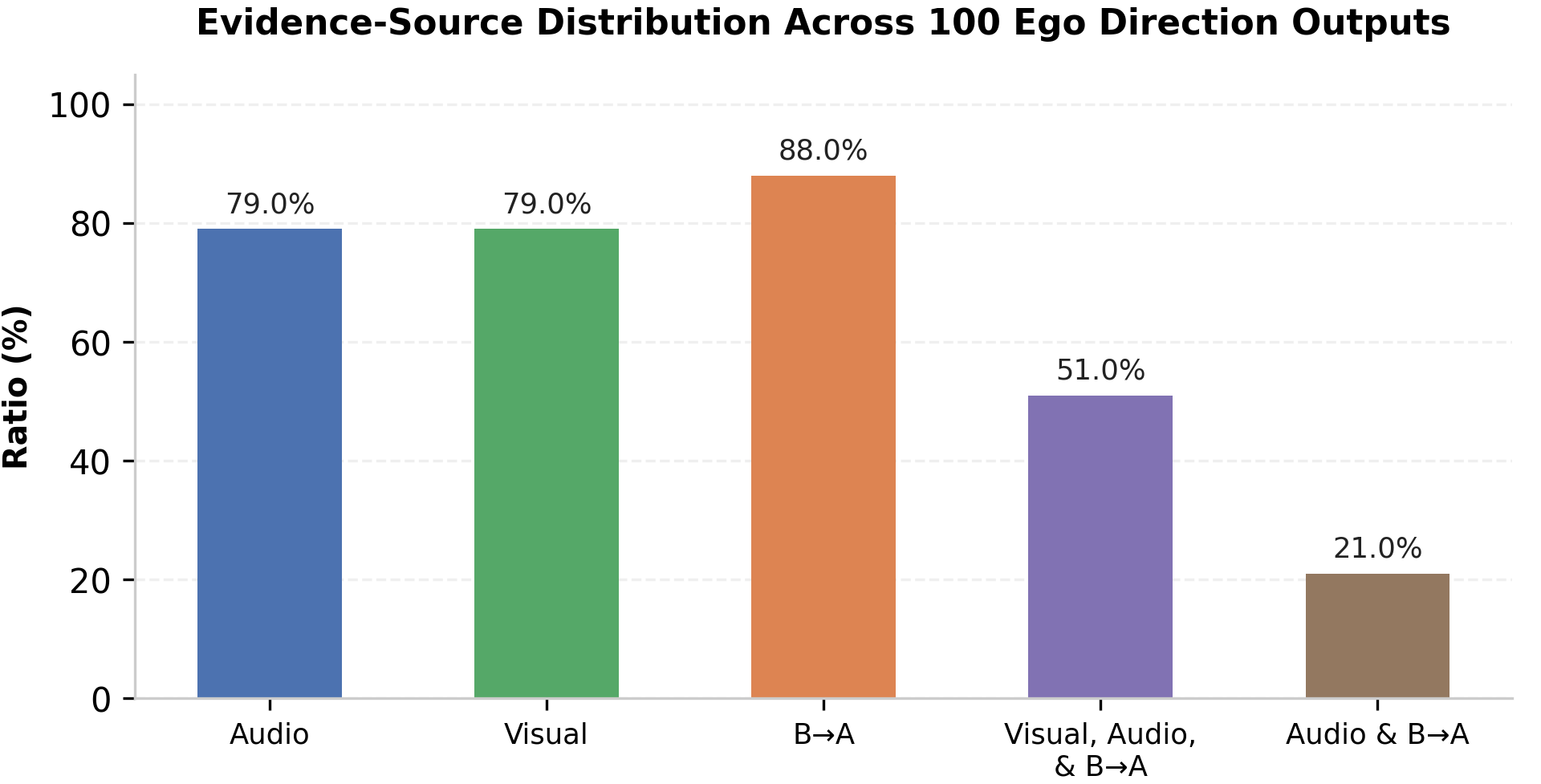}
\caption{\textbf{Evidence-source distribution across 100 ego direction outputs.} The categories are non-exclusive because one output may reference multiple clues simultaneously. The figure shows the percentage of outputs that mention audio evidence, visual evidence, B$\rightarrow$A judgment, joint use of visual/audio/B$\rightarrow$A evidence, and primary reliance on audio together with B$\rightarrow$A reasoning.}
\label{fig:evidence_dist}
\end{figure}

To understand how the final ego direction answers are produced, we analyze the clues explicitly referenced in 100 model outputs. We count whether each output mentions visual evidence, audio evidence, or the B$\rightarrow$A perspective judgment. Because a single output may reference multiple clues simultaneously, the categories shown in Figure~\ref{fig:evidence_dist} are not mutually exclusive, and their percentages do not sum to 100\%.

The B$\rightarrow$A judgment is the most frequently referenced evidence type, appearing in 88 out of 100 outputs. This indicates that reverse-perspective reasoning is not merely an auxiliary computation but is actively incorporated into most final decisions. Visual and audio evidence are each mentioned in 79 outputs, showing that both perceptual modalities contribute extensively to the reasoning process. More importantly, 51\% of the outputs jointly use visual, audio, and B$\rightarrow$A evidence. This result demonstrates that the framework frequently performs genuine multi-source integration rather than selecting only one modality. These cases correspond to the intended operating mode of \textsc{EpiGate}, in which perceptual observations are cross-checked against the reverse spatial relationship before the final answer is produced.

A further 21\% of outputs primarily rely on audio evidence together with the B$\rightarrow$A judgment. This combination is particularly relevant when Agent B is outside Agent A's current visual field or when direct visual observations are unreliable. In these cases, audio provides a candidate spatial direction, while B$\rightarrow$A reasoning supplies an additional consistency constraint. Overall, the evidence analysis shows that the final outputs are supported by overlapping and complementary sources. The model does not simply default to the visually dominant modality; instead, it frequently incorporates audio localization and reverse-perspective reasoning into the final ego-centric direction decision.

\subsection{Noise-Type Analysis of Prediction Changes}

\begin{figure}[t]
\centering
\includegraphics[width=.8\linewidth]{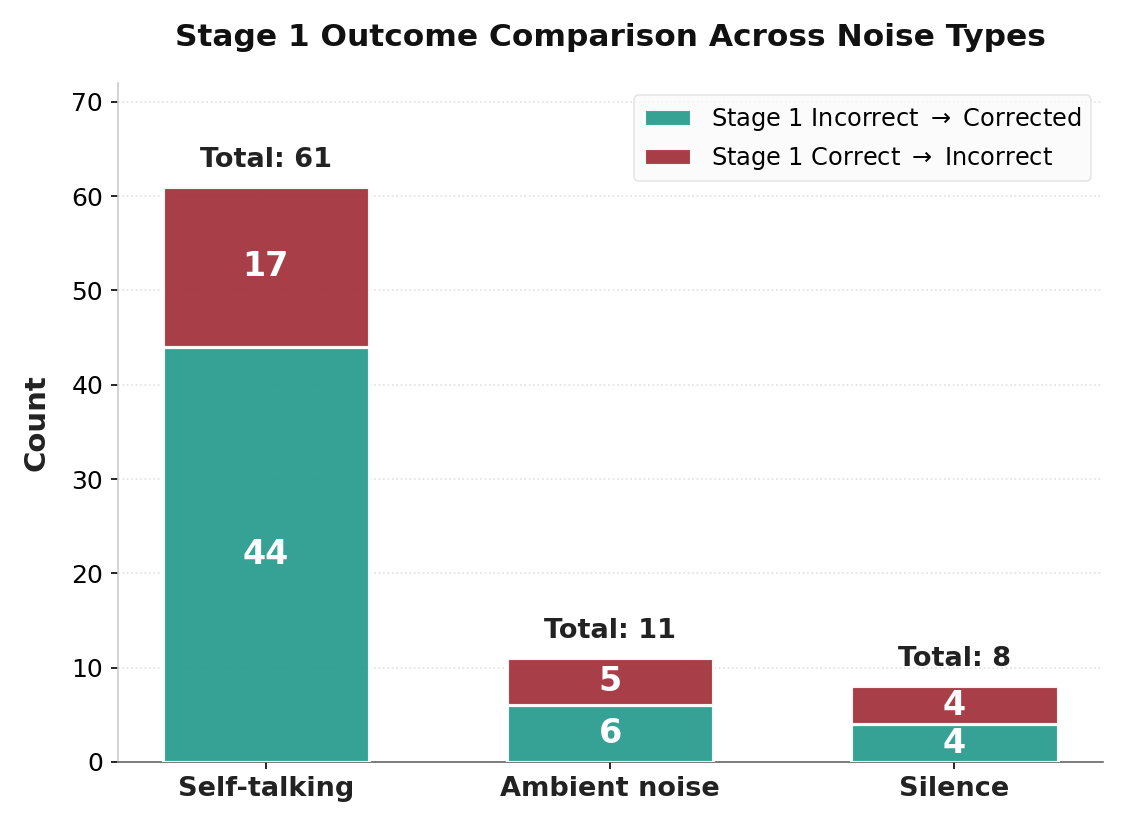}
\caption{\textbf{Stage-1 outcome changes across noise types.} The green portions denote samples whose incorrect Stage-1 predictions are corrected by the final reasoning stage, while the red portions denote samples whose correct Stage-1 predictions are changed into incorrect final predictions.}
\label{fig:noise_correction}
\end{figure}

To further analyze how the final reasoning stage modifies the initial visual prediction, we divide the changed samples into two groups: cases in which an incorrect Stage-1 prediction is corrected by the final \textsc{EpiGate} reasoning, and cases in which a correct Stage-1 prediction is changed into an incorrect final prediction. Figure~\ref{fig:noise_correction} reports the corresponding counts under different acoustic conditions.

Self-talking accounts for the majority of prediction changes. Under self-talking interference, the final reasoning stage corrects 44 incorrect Stage-1 predictions, while degrading 17 initially correct predictions. The corresponding counts are much lower under ambient noise, with 6 corrected and 5 degraded samples, and under silence, with 4 corrected and 4 degraded samples. These results show that the proposed reasoning pipeline has its largest effect in self-talking scenarios. In particular, the number of corrected samples is substantially larger than the number of degraded samples under self-talking, indicating that cross-modal and reverse-perspective reasoning can often suppress misleading self-generated speech. By contrast, the nearly balanced outcomes under ambient noise and silence suggest that these conditions provide weaker or less discriminative auxiliary evidence.



 \paragraph{Discussion} We can see that explicit coordinate-frame and perspective instructions are essential for reliable spatial inference. And the final predictions frequently integrate visual, audio, and B$\rightarrow$A clues rather than relying on a single observation channel. However, a small proportion of samples deteriorate after correction, showing a more comprehensive reasoning pipeline including spatial-temporal relations are necessary for a more robust architecture. 

\subsection{Qualitative Analysis}

\begin{figure}[h!]
  \centering
  \subfigure[Agent A's view. Agent B is outside A's visual field, leading to an incorrect Stage-1 localization.]{
    \label{fig:qualitative_demo_tom_a}
    \includegraphics[width=0.8\linewidth]{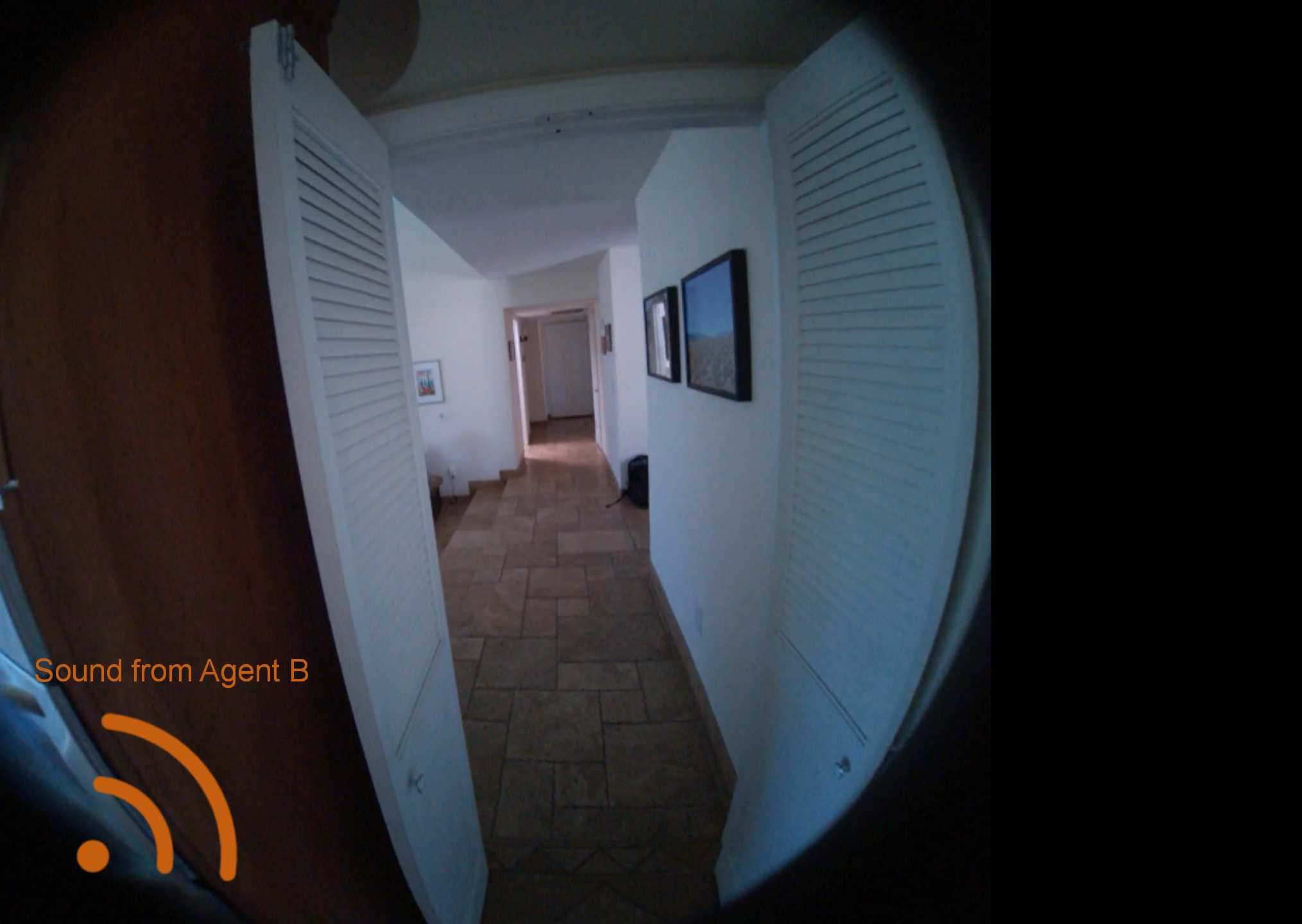}
  }
  \\ \vspace{1.5ex} 
  \subfigure[Inferred $B$-centric view reconstructed from Agent $A$'s observations. Agent B observes Agent A while speaking, providing a valid clue for Stage-2 ToM reasoning.]{
    \label{fig:qualitative_demo_tom_b}
    \includegraphics[width=0.8\linewidth]{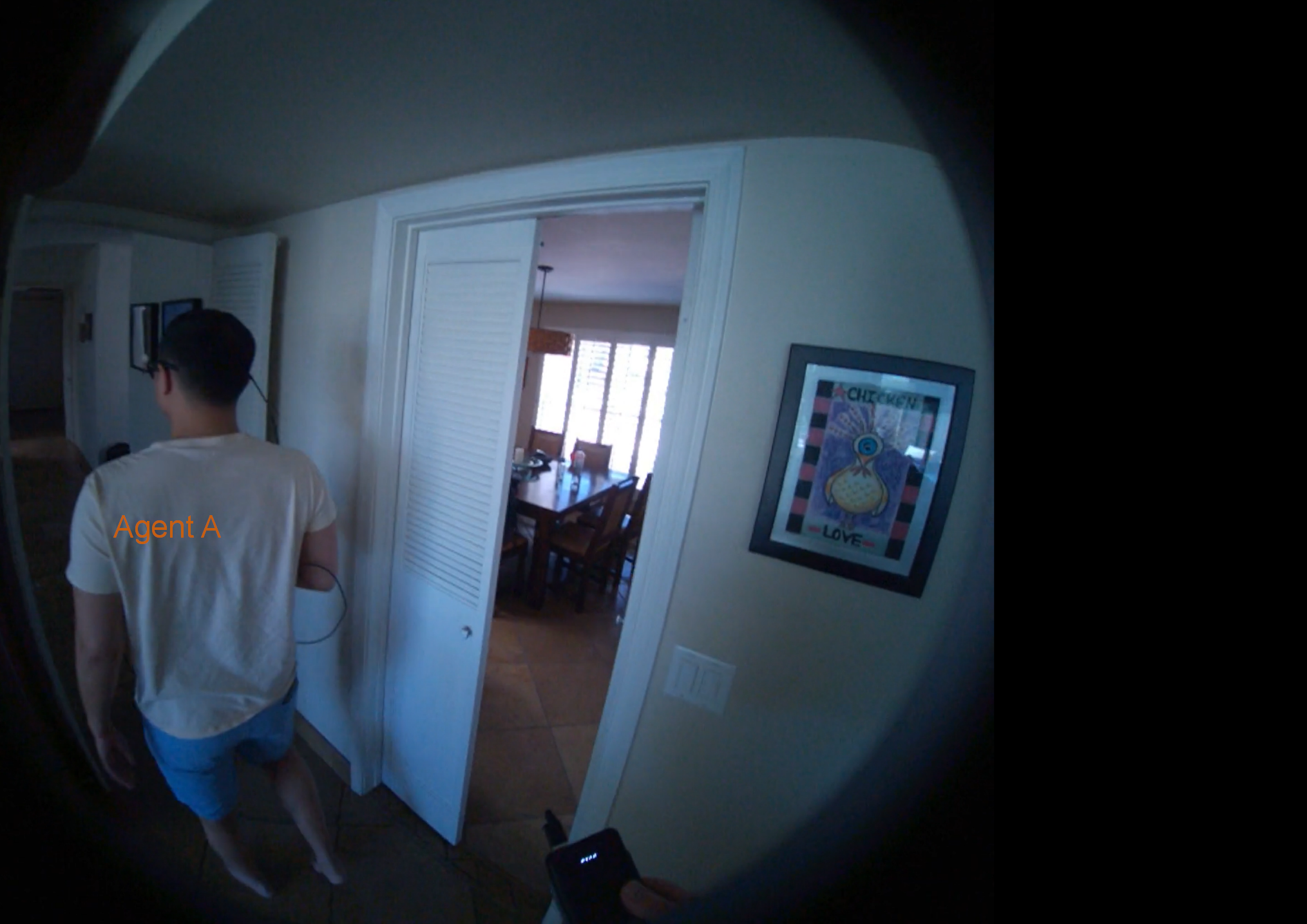}
  }
  \caption{\textbf{Qualitative demo of cross-reasoning ToM correction.} An asymmetric-visibility scenario where Agent A cannot visually see Agent B, while Agent B sees Agent A and speaks. Stage-1 visual reasoning fails due to field-of-view limits. By incorporating $B \rightarrow A$ perspective projection with the acoustic cue, \textsc{EpiGate} successfully corrects the spatial direction.}
  \label{fig:qualitative_demo_tom}
\end{figure}

We further provide a representative qualitative demo \ref{fig:qualitative_demo_tom} to illustrate how Stage-2 Theory-of-Mind reasoning corrects an incorrect Stage-1 prediction under asymmetric visibility. In this case, Agent A cannot see Agent B, while Agent B can see Agent A and is actively speaking. Because Agent B is outside Agent A's visual field, the Stage-1 visual localization fails to correctly determine the target direction. However, by introducing the B$\rightarrow$A perspective constraint and integrating the speaking cue, the final ToM reasoning stage successfully recovers the correct ego direction. This case illustrates the importance of reverse-perspective reasoning for resolving out-of-view localization errors.



\section{Conclusion}
\label{sec:conclusion}

We addressed the challenge of sensory degradation under interference by introducing \textsc{EpiGate}, a novel dual-order spatial-reasoning framework for noise-resilient audio-visual question answering. Moving beyond idealized benchmarks, we constructed a challenging, interference-augmented evaluation set based on AEA and SAVVY-Bench annotations. By coupling $A \rightarrow B$ egocentric perception with $B \rightarrow A$ perspective projection, \textsc{EpiGate} establishes an explicit epistemic verification mechanism that effectively gates out deceptive acoustic distractors and ambient noise. Empirical results demonstrate the compelling effectiveness of our reciprocal pipeline, highlighting the power of cognitive spatial grounding as a robust alternative. Future work will extend by integrating continuous 3D geometric estimation, temporal spatial modeling and motion priors.

\bibliography{epigate}


\end{document}